\documentclass[10pt,conference]{IEEEtran}
\IEEEoverridecommandlockouts

\usepackage{cite}
\usepackage{amsmath,amssymb}
\usepackage{graphicx}
\usepackage{booktabs}
\usepackage[hidelinks]{hyperref}
\usepackage{url}
\usepackage{xcolor}

\renewcommand{\footnoterule}{%
  \kern -3pt
  \hrule width 0.4\columnwidth height 0.4pt
  \kern 2.6pt}

\newcommand{\AS}{AS14593}

\title{Inferring Starlink Latency Structure from\\
       Public RIPE Atlas Measurements}

\author{
\IEEEauthorblockN{Jiaxian Tu\textsuperscript{1},\;
Yuxuan Li\textsuperscript{1},\;
Shenghe Xu\textsuperscript{2,\,$\dagger$}\thanks{\textsuperscript{$*$}Corresponding author.\quad\textsuperscript{$\dagger$}Work done outside of Amazon.},\;
Lifan Mei\textsuperscript{1,\,$*$}}
\IEEEauthorblockA{\textsuperscript{1}School of Advanced Technology, Xi'an Jiaotong-Liverpool University \quad
\textsuperscript{2}Amazon.com, Inc.\\
\texttt{\{Jiaxian.Tu23,\,Yuxuan.Li2302\}@student.xjtlu.edu.cn}\\
\texttt{shenghexu@gmail.com,\;Lifan.Mei@xjtlu.edu.cn}}
}

\begin{document}
\maketitle

\begin{abstract}
Most Starlink studies rely on owned dishes, browser extensions, or
active terrestrial scans that outsiders cannot easily reproduce.
We ask how much Starlink latency can be inferred from public RIPE
Atlas built-in pings alone, and where this falls short.
\,\,We use $897{,}949$ samples from 122 probes on SpaceX \AS{} over
7 days, plus TLEs and a 42-entry corpus of disclosed Starlink-related
entities (FCC earth stations, BGP-inferred peering/PoPs, IXP sites).
\,\,We find: (1)~median RTTs form four clusters near 23/42/71/125\,ms;
(2)~$d_{\text{pub}}$ (distance to the nearest disclosed entity)
correlates moderately with RTT ($\rho_s\!=\!0.40$), yet the slowest
cluster includes both remote probes (Marshall Is., Guam) and cases
unexplained by distance (Mongolia, Iran, Jordan);
(3)~$\sim$240\,s sampling cannot resolve 15\,s handovers from
owned-dish studies.
\,\,Limits: anycast root-DNS mixes Starlink and DNS routing; the
public corpus is sparse outside NA/EU.
\end{abstract}

\vspace{-5pt}

\section{Introduction}
\label{sec:intro}
\vspace{-3pt}

Starlink is now the largest commercial LEO constellation
($>$7{,}000 active satellites~\cite{celestrak}). Starlink
performance studies have used owned dishes and browser
extensions~\cite{multifaceted},
active scanning of the terrestrial
network~\cite{beneath}, or re-analyses of third-party
measurement platforms~\cite{bajpai}.
Prior public-data work has already noted regional latency
variation and the effect of ground-station proximity.

We focus narrowly on what RIPE Atlas built-in pings can show
about Starlink. RIPE Atlas is a global measurement network
operated by RIPE NCC; built-in pings to root DNS servers run
continuously from every probe and require no new measurement
setup on our side~\cite{atlas-builtin}. Our contribution is a
concrete map of what RIPE Atlas does recover (coarse latency
groups, a moderate distance--RTT relationship) and the specific
cases where it does not (slow probes that public infrastructure
cannot explain, handover events at sub-second timescales).

\section{Datasets and Method}
\label{sec:data}

\textbf{Probe corpus.} On 2026-05-20 the RIPE Atlas
API~\cite{atlas-builtin} reports 125 active IPv4 probes on \AS{}
(Starlink's autonomous system); 122 had $\geq$2{,}400 successful
samples over our 7-day window. Each probe pings three IPv4 root
DNS anchors (\texttt{k.root}, \texttt{f.root}, \texttt{b.root};
msm-ids 1001/1004/1010) approximately every 240\,s. We collect
$897{,}949$ successful samples across 39 countries.

\textbf{Anycast caveat.} The three root-DNS targets are
\emph{anycast}, so RTT mixes Starlink's access path with the
DNS routing decision at sample time. Replication against fixed
non-anycast endpoints (e.g., specific RIPE Atlas anchors) is a
natural follow-up.

\textbf{Starlink TLEs.} 2026-05-20 CelesTrak
snapshot~\cite{celestrak} contains $10{,}360$ catalogued
elements; we propagate with SGP4 when needed.

\textbf{Public infrastructure corpus.} We compile 42 publicly
disclosed Starlink-related entities of three kinds:
(a)~licensed earth-station gateways from FCC IBFS/ICFS
filings~\cite{fcc}; (b)~peering points and PoPs (Points of
Presence) for \AS{} inferred from public BGP (Border Gateway
Protocol) data---indicative of network attachment, not
authoritative ground-station locations; (c)~known IXP (Internet
Exchange Point) sites. Coverage is dense in NA/EU and sparse
elsewhere. For each probe we compute $d_{\text{pub}}$, the
great-circle distance to the nearest of these 42 entities.

\textbf{Group discovery.} The main metric is per-probe median
RTT across the three anchors. We run 1-D $k$-means on
$\log_{10}(\text{median RTT})$. The short/medium/long ordering
is qualitatively stable across $k\!\in\!\{3,4,5\}$; we use
$k\!=\!4$ as the working choice since it isolates the
longest-latency cases. At $k\!=\!4$ the cluster centers are
23.4, 42.1, 71.2, 125.4\,ms and data-driven boundaries are
$\{31, 55, 95\}$\,ms; we label the four groups
\textbf{T1}--\textbf{T4} in order of increasing RTT.

\begin{figure*}[t]
\centering
\includegraphics[width=0.70\textwidth]{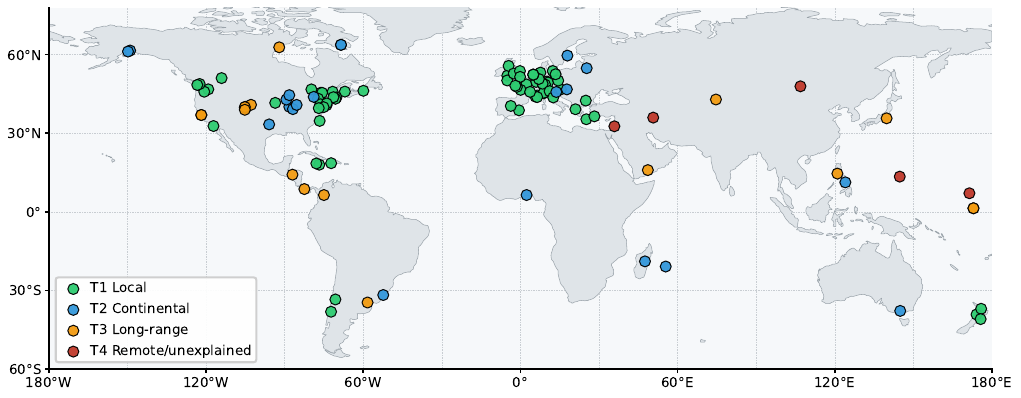}
\caption{122 public RIPE Atlas probes on \AS{}, colored by
inferred latency group. T4 (red) splits into two cases: probes
geometrically far from any of our 42 disclosed entities
(Marshall Is., Guam) and probes reachable to a disclosed entity
yet not explained by $d_{\text{pub}}$ alone (Mongolia, Iran,
Jordan). See Table~\ref{tab:t4}.}
\label{fig:worldmap}
\end{figure*}

\vspace{-4pt}

\section{Findings}
\label{sec:results}

\vspace{-4pt}

\begin{figure*}[!t]
\centering
\includegraphics[width=0.32\textwidth]{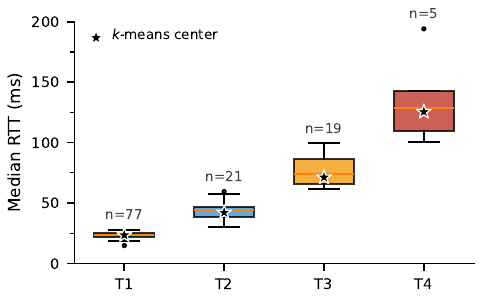}\hfill
\includegraphics[width=0.32\textwidth]{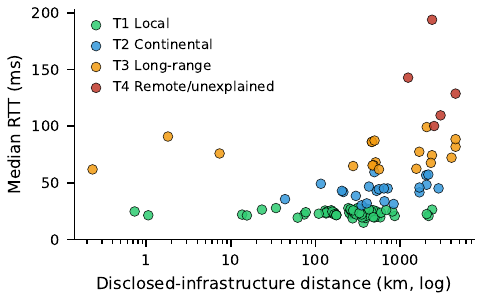}\hfill
\includegraphics[width=0.32\textwidth]{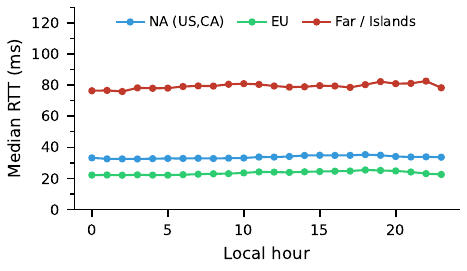}
\caption{\textbf{Left:} per-group median-RTT distribution with
$k$-means centers ($\star$).
\textbf{Middle:} median RTT vs.\ $d_{\text{pub}}$ (great-circle
distance to the nearest of 42 publicly disclosed Starlink-related
entities, log scale). Spearman $\rho_s\!=\!0.40$
($p\!<\!10^{-5}$). T3/T4 concentrate in the upper-right; several
T4 probes (JO, IR, MN) sit at moderate $d_{\text{pub}}$ and are
not explained by distance alone.
\textbf{Right:} median RTT by longitude-corrected local hour for
three regional aggregates---EU $\sim$20\,\% evening rise,
NA $\sim$10\,\%, remote-island/Far probes diurnally flat.}
\label{fig:detail}
\end{figure*}

\textbf{F1: Four broad latency groups.}
Fig.~\ref{fig:detail} (left) shows the per-group median-RTT
distribution; $k$-means centers ($\star$) sit within 5\,ms of
the box medians, and group sizes are $\{77, 21, 19, 5\}$. The
same ordering appears at $k\!=\!3$ and $k\!=\!5$; we report
$k\!=\!4$ because it isolates the smallest, most informative
group, not because four is the only valid choice.

\textbf{F2: $d_{\text{pub}}$ correlates moderately with RTT.}
Fig.~\ref{fig:detail} (middle): Spearman $\rho_s\!=\!0.40$
($p\!<\!10^{-5}$). A threshold $d_{\text{pub}}\!\ge\!2{,}500$\,km
selects 7 probes, 6 in T3/T4 (point precision $\sim$86\,\%;
the $n\!=\!7$ exact 95\,\% binomial confidence interval is
$\approx[42\%, 100\%]$). We use this as a \emph{directional}
signal: distance to public infrastructure tracks RTT, but not
tightly enough to act as a precise classifier. The 2{,}500\,km cut
is the observed inflection on this dataset; the exact value is
sensitive to which entities enter the corpus.

\begin{table}[t]
\centering
\scriptsize
\setlength{\tabcolsep}{3pt}
\caption{The five T4 probes, separated by mechanism.
cc = ISO 3166-1 alpha-2 country code (MH = Marshall Islands,
GU = Guam, MN = Mongolia, IR = Iran, JO = Jordan).
``geometric'' = no disclosed entity within plausible bent-pipe
range; ``unexplained'' = entity reachable, yet observed RTT
exceeds what $d_{\text{pub}}$ alone predicts.}
\label{tab:t4}
\begin{tabular}{rlrrl}
\toprule
prb id & cc & $d_{\text{pub}}$ (km) & RTT (ms) & Mechanism \\
\midrule
64237   & MH & 4{,}528 & 128.8 & geometric \\
65337   & GU & 2{,}525 & 100.2 & geometric \\
1010672 & MN & 3{,}010 & 109.6 & unexplained \\
1012845 & IR & 2{,}389 & 194.1 & unexplained \\
1002312 & JO & 1{,}244 & 142.9 & unexplained \\
\bottomrule
\end{tabular}
\end{table}

Table~\ref{tab:t4} distinguishes two cases. Marshall Islands
and Guam fall outside plausible reach of any disclosed entity;
the public corpus is consistent with the observed RTT.
Mongolia, Iran, and Jordan are reachable to a disclosed entity
yet observed RTT exceeds what $d_{\text{pub}}$ alone predicts.
These are \emph{not explained by public infrastructure
distance}; the likely explanations are unobserved
routing/peering constraints or missing infrastructure
visibility---not direct evidence of a policy cause.

\textbf{F3: Built-in pings cannot see 15\,s handovers.}
RIPE Atlas built-in pings fire approximately every 240\,s with
sub-2\,s jitter. The 15\,s satellite handover known from owned
dish studies~\cite{multifaceted}
requires sub-second cadence aligned to the handover boundary,
and pooled across-probe samples
($P(\Delta_t\!>\!20\,\text{ms})\!\sim\!1.5\%$) do not break
through residual noise. This is an undersampling issue, not a
fundamental sampling-theoretic limit, but it is decisive in
practice: higher-cadence user-defined measurements ($\leq$1\,s)
are required.

\section{Limitations and Validation Path}
\label{sec:discussion}
\vspace{-3pt}

\textbf{Limits.}
(L1)~Anycast root-DNS targets mix Starlink access latency with DNS routing.
(L2)~The 42-entity corpus mixes gateways, PoPs, peering points, and IXPs of uneven authority, and is sparse outside North America and Europe; $d_{\text{pub}}$ is thus a proxy for distance to \emph{public} infrastructure, not the true Starlink path.
(L3)~The $d_{\text{pub}}\!\ge\!2{,}500$\,km flag rests on only 7 probes---directional, not a calibrated classifier.
(L4)~Seven-day medians smooth diurnal and orbital variation.

\textbf{Validation.}
To test whether sparse public data creates false anomalies, we run a geometric bent-pipe lower-bound simulation (TLEs + 42 entities).
For T4: MH/GU sit within 15\,ms of the simulated minimum; MN/IR/JO exceed it by 48--112\,ms, and the excess persists even if a gateway is placed at the probe.
The ``unexplained'' label is therefore not an artifact of sparse public data alone---a consistency check, not a substitute for dish measurements.

\textbf{Next.}
Fixed non-anycast anchors~(L1); broader public infrastructure corpus~(L2); bootstrap CIs and longer windows~(L3,~L4); $\leq$1\,s user-defined measurements for handover detection~(F3).

\enlargethispage{8\baselineskip}
\bibliographystyle{IEEEtran}
\bibliography{refs}

\end{document}